\documentclass[pdftex]{pasj01}
\Received{$\langle$reception date$\rangle$}
\Accepted{$\langle$acception date$\rangle$}
\Published{$\langle$publication date$\rangle$}
\usepackage{bm}	
\usepackage{natbib}
\usepackage{xcolor}
\usepackage{etoolbox}
\makeatletter
\let\ps@firstpage\ps@headnombre
\patchcmd{\@@maketitle}
  {\begingroup\historyfont
   Received \@make@formatted@date\rdate
   ; Accepted \@make@formatted@date\adate\par\vspace*{8.5pt}%
   \endgroup}
  {}
  {}
  {\PackageError{arxiv}{Could not remove PASJ history line}{}}
\makeatother

\begin{document}
\title{The Fate of Rapidly Rotating Protostars during Kelvin-Helmholtz Contraction}
\author{Kenji Eric Sadanari\altaffilmark{1,*}}%
\author{Hajime Susa\altaffilmark{2}}%
\altaffiltext{1}{Ecole Normale Sup\'{e}rieure de Lyon, Centre de Recherche Astrophysique de Lyon, UMR5574, 69007 Lyon, France}
\altaffiltext{2}{Department of Physics, Konan University, Okamoto, Kobe, Hyogo 658-8501, Japan}
\email{kenji.sadanari@ens-lyon.fr}


\maketitle
\begin{abstract}
Binary systems are a common outcome of star formation, and some are so close that the two stars are in contact. However, the formation pathway of such close or contact binaries, especially in young systems, remains unclear. In this study, we revisit the fission scenario, in which a rapidly rotating protostar splits into two components during Kelvin--Helmholtz (KH) contraction. To this end, we perform three-dimensional hydrodynamic simulations of a contracting, rotating, star-like object with radiative energy loss. The contracting object spins up and approaches the rotational break-up limit. 
We find that surface overflow is triggered before the onset of the classical non-axisymmetric dynamical instability, as density-wave perturbations push the surface material outward. The subsequent transfer of mass and angular momentum from the central object to the disk self-regulates further spin-up, preventing the object from evolving toward fission. Instead, our results suggest that a spun-up protostar can continuously lose mass through surface overflow during KH contraction.
\end{abstract}
\section{Introduction}\label{Sec:introduction}
A large fraction of stars reside in gravitationally bound binary systems, with the binary fraction increasing with stellar mass and reaching $>80\%$ for O-type stars ($M>15\ M_{\rm \odot}$, e.g., \citealt{Sana2012}). Observed binary separations span a wide range, from $\sim 10^5$ au to less than a few hundred $R_{\odot}$ (e.g., \citealt{Duchene2013}; \citealt{Offner2023}). Interestingly, a substantial fraction of close binaries are observed as contact binaries, in which the two stars are close enough for their surfaces to touch and share a common Roche equipotential surface (e.g., \citealt{Szymanski2001}; \citealt{Qian2006}; \citealt{Pribulla2007};  \citealt{Martins2017}; \citealt{Mahy2020}; \citealt{Janssens2021}). Massive close binaries undergo mass transfer, envelope stripping, and mergers, leading to the formation of magnetic stars (e.g., \citealt{Schneider2016}) and rapidly rotating B/Be stars (e.g., \citealt{Podsiadlowski2006}; \citealt{Vanbeveren2013}), which are considered progenitors of Type II/Ib/c supernovae (e.g., \citealt{Podsiadlowski1992}; \citealt{Yoon2010}; \citealt{Eldridge2013}; \citealt{Menon2019}) and long gamma-ray bursts (e.g., \citealt{Yoon_langer2005}; \citealt{Woosley_Bloom2006}). Compact binary mergers, which can originate from close binary systems, are associated with extreme explosion transients such as kilonovae and gamma-ray bursts, as well as the emission of gravitational waves (e.g., \citealt{Bloom2006}; \citealt{Hotokezaka2013}; \citealt{Abbott2017}). Therefore, understanding the formation of massive close binaries is essential for investigating the origin of a wide range of high-energy astrophysical phenomena.

Binary systems are generally thought to form through fragmentation, producing gravitationally bound protostellar pairs before they reach the main sequence (MS). In this picture, the initial separation is set by the characteristic fragmentation scale, which decreases from filament to cloud/core and then to disk (see the review by \citealt{Offner2023}). However, even disk fragmentation typically produces separations of several tens of au, wider than the closest observed binaries. Moreover, subsequent gas accretion can further widen the orbit by adding angular momentum. Therefore, close binary formation requires efficient angular momentum removal, which can be driven by gravitational torques arising from interactions with the surrounding disk gas or other protostars (e.g., \citealt{Bate2002}; \citealt{Zhu2012}; \citealt{Vorobyov_Basu2015}; \citealt{Meyer2018}; \citealt{Oliva_Kuiper2020}; \citealt{Chon2026}), and by magnetic effects such as magnetic braking and outflows (e.g., \citealt{Machida2008}; \citealt{Lund2018}; \citealt{Sakai_Machida2020}; \citealt{Harada2021}). In dense stellar environments, dynamical capture has also been discussed as a robust pathway (e.g., \citealt{Press_Teukolsky1977}; \citealt{Murray1991}; \citealt{Hurley2007}).

Observational evidence suggests that at least some close binaries are already established by the time the stars reach the zero-age main sequence (ZAMS). For low-mass stars, \citet{Kounkel2019} have shown that the separation distribution of binaries at the T Tauri stage is similar to that of main-sequence binaries. For massive systems, \citet{Menon2021} found that a large fraction of close binaries are young and located near the ZAMS. These results indicate that some close binaries are already established during the pre-MS phase.

During the pre-MS phase, protostars can inflate to several hundred $R_{\rm \odot}$ due to the entropy supplied by accreting gas, particularly in the high-accretion-rate environments of massive star formation (e.g., \citealt{Hosokawa2009}). As a result, binaries can avoid merger only if their separation is also of order several hundred $R_{\rm \odot}$ (\citealt{Kirihara2023}). This makes it difficult to explain young close binaries, since their separations must shrink by one to two orders of magnitude during the short Kelvin--Helmholtz (KH) contraction phase, in which the inflated protostars radiate away their gravitational energy and contract toward the MS. It remains unclear whether known angular-momentum transport mechanisms can drive such rapid shrinkage, leaving the formation of close binaries an open problem.

In this study, we revisit the long-debated “fission scenario”, which was actively discussed up to the early 2000s as a possible formation mechanism of close binaries. \citeauthor{Lebovitz1972} (\citeyear{Lebovitz1972}, \citeyear{Lebovitz1974}) proposed the following sequence in the context of star formation: as a rotating protostar undergoes KH contraction, it spins up, increasing its ratio of rotational to gravitational energy, $\beta_{\rm rot} \equiv E_{\rm rot}/|E_{\rm grav}|$. When $\beta_{\rm rot}$ reaches a critical value $\beta_{\rm rot, d}$, nonaxisymmetric dynamical instabilities are excited, rapidly amplifying the $m=2$ bar-mode perturbation. The protostar then evolves into an elongated, bar-like configuration. Continued further contraction leads to the fission of the protostar into two components, ultimately evolving to a close binary.

The critical value $\beta_{\rm rot,d}$ has been extensively investigated via linear stability analyses of equilibrium sequences of self-gravitating rotating objects. For an incompressible, uniformly rotating Maclaurin spheroid, the classical stability analysis gives a critical value of $\beta_{\rm rot,d}=0.2738$ (\citealt{Chandrasekhar1969}). This value has been found to remain within $\beta_{\rm rot,d}\simeq 0.26$--$0.28$ even for different polytropic indices and rotation profiles (e.g., \citealt{Ostriker_Bodenheimer1973}; \citealt{Toman1998}). In addition to this classical high-$\beta$ instability, strongly differentially rotating objects can also develop so-called low-$\beta$ bar-mode instabilities even at $\beta_{\rm rot}\simeq 0.01$, interpreted as dynamical shear instabilities (e.g., \citealt{Shibata2002,Shibata2003}; \citealt{Watts2005}).

The nonlinear evolution after the onset of high-$\beta$ dynamical instabilities has been extensively investigated through multidimensional hydrodynamical simulations (e.g., \citealt{Tohline1985}; \citealt{Durisen1986}; \citealt{Williams1987}; \citealt{Imamura2000}; \citealt{Cazes2000}). 
These studies showed that, as theoretically expected, models with $\beta_{\rm rot} > \beta_{\rm rot,d}$ develop a bar-mode instability. However, the bar does not undergo fission; instead, it rapidly evolves into spiral arms that transport angular momentum and mass outward, producing a central bar-like core surrounded by a disk or ring. These simulations, however, neglected the KH contraction process, which is a key assumption in the original scenario of \citeauthor{Lebovitz1972} (\citeyear{Lebovitz1972}, \citeyear{Lebovitz1974}). Consequently, it remains unclear whether fission can indeed produce close binaries or whether the evolution terminates with mass shedding through spiral arms.

In this work, we investigate how a protostar-like rotating object evolves during the contraction process itself. To this end, we perform three-dimensional hydrodynamical simulations of self-gravitating rotating spheres that contract quasi-hydrostatically under radiative energy loss. We aim to clarify how spin-up during KH contraction drives the system into the unstable regime and whether this evolution can lead to fission-like outcomes.

This paper is organized as follows.
Section \ref{sec2} describes the numerical methods and initial setup. In section \ref{sec3}, we first present an overview of the evolution of a star-like object as it spins up during KH-like contraction (section \ref{sec3.1}). We then assess the robustness of our results through resolution studies (section \ref{sec3.2}). Finally, based on our simulations and comparison with classical studies, we examine whether fission is likely to occur during KH contraction (section \ref{sec3.3}). Section \ref{sec4} summarizes our findings and discusses their implications for close binary formation.
\section{Numerical Method}\label{sec2}
\subsection{Code Description}
We perform three-dimensional hydrodynamical simulations of a rotating, hydrostatic, star-like sphere with energy transport. The simulations are carried out with SFUMATO, a mesh-based, self-gravitating magnetohydrodynamics code (\citealt{Matsumoto2007}). The hydrodynamics equations are solved using a Godunov-type scheme with the HLLC Riemann solver, achieving second-order accuracy in both time and space. To avoid the numerical instabilities near shocks and to improve the accuracy of low-Mach number flows, we adopt the numerical prescription proposed by \citet{Minoshima2021}. Self-gravity is solved with a multigrid method in the fully conservative formulation of \citet{Mullen2021} to improve total energy conservation. Without this formulation, a hydrostatic gas sphere suffers from artificial expansion due to numerical heating and fails to remain in equilibrium. 

The governing hydrodynamics equations are as follows: the equation of continuity, 
\begin{eqnarray}
\label{eq_eoc}
\frac{\partial \rho}{\partial t} + \nabla \cdot \left( \rho \bm{v} \right) = 0,
\end{eqnarray}
the equation of motion,
\begin{eqnarray}
\label{eq_eom}
\rho \frac{\partial \bm{v}}{\partial t} + \rho \left( \bm{v}\cdot \nabla \right)\bm{v} = - \nabla p - \rho \nabla \phi , 
\end{eqnarray}
the gas energy equation,
\begin{eqnarray}
\label{eq_energy}
\frac{\partial e}{\partial t} + \nabla \cdot \left[ \left(  e+ p\right)\bm{v} \right] = 
-\rho \bm{v} \cdot \nabla \phi 
- \nabla \cdot \bm{F}_{\rm trans} - q_{\rm rad} - q_{\rm cool}, 
\end{eqnarray}
and the Poisson equation for gravity, 
\begin{eqnarray}
\label{eq_poisson}
\nabla^2 \phi = 4 \pi G \rho,
\end{eqnarray}
where $\rho$, $\bm{v}$, $p$, $\phi$, and $e$ are the gas density, gas velocity vector, gas pressure, gravitational potential, and total gas energy density per unit volume, respectively.
$\bm{F}_{\rm trans}$, $q_{\rm rad}$, and $q_{\rm cool}$ denote the energy transport flux vector within the stellar interior, the rate of energy release near the stellar surface, and the cooling rate of the envelope gas outside the stellar object, respectively (see section \ref{sec2.2} for details).
The total gas energy density is given by 
\begin{eqnarray}
\label{eq_e_total}
e = \frac{1}{2}\rho|\bm{v}|^2 + \frac{p}{\gamma-1},
\end{eqnarray}
where $\gamma$ is the adiabatic index, which we assume to be a constant value of $\gamma = 5/3$.
We also assume the metal-free ionized gas with a fixed mean molecular weight given by $\mu = (2X+3Y/4)^{-1}=16/27$, where the hydrogen and helium mass fractions are $X=0.75$ and $Y=0.25$, respectively. 
 
We initially set a cubic computational domain with a side length of $L_{\rm box}=960\,R_{\odot}$. 
We adopt a hierarchical nested grid with $N_{\rm cell}=256$ cells per side at each level. 
To examine the dependence of our results on spatial resolution, we perform three simulations with different initial maximum refinement levels, $l_{\rm max,init}=1,\,2,$ and $3$. The corresponding minimum cell sizes are $h_{\rm min}=L_{\rm box} N_{\rm cell}^{-1} 2^{-l_{\rm max,init}}\simeq 1.88,\,0.94,$ and $0.47\,R_{\odot}$, respectively. As the star contracts, the effective resolution decreases; therefore, we introduce additional refinement levels during the simulations. Fig.~\ref{fig6}(a) shows the time evolution of the central Jeans number, $N_{\rm J}\equiv L_{\rm J}/h_{\rm min}$, commonly used to quantify the resolution of self-gravitating systems, where $L_{\rm J}$ is the Jeans length.
\subsection{Energy Extraction from the Stellar Object}\label{sec2.2}
To model KH-like contraction, we account for energy extraction from a star-like object through two processes: the outward diffusive transport of internal energy within the star and its release near the stellar surface.

Energy transport in the stellar interior is described by the second term on the right-hand side of equation (\ref{eq_energy}).
Since the stellar interior is sufficiently optically thick, the gas and radiation are in local thermodynamic equilibrium (LTE). Accordingly, the energy transport flux $\bm{F}_{\rm trans}$ can be written in a diffusive form as
\begin{eqnarray}
\label{eq_Ftrans}
\bm{F}_{\rm trans} = - k_{\rm diff} \nabla T,
\end{eqnarray}  
where $k_{\rm diff}$ is the diffusion coefficient and $T$ is the gas temperature. We prescribe $k_{\rm diff}$ as
\begin{eqnarray}
\label{eq_kdiff}
k_{\rm diff} = \min \left( k_{\rm rad},\ k_{\rm max} \right) ,
\end{eqnarray}  
where $k_{\rm rad}$ is the diffusion coefficient for radiative transport, and $k_{\rm max}$ is the imposed upper limit.

In the optically thick LTE regime, $k_{\rm rad}$ is given as 
\begin{eqnarray}
\label{eq_krad}
k_{\rm rad} = \frac{4acT^3}{3\kappa \rho}f_{\rm col}f_{\rm limit},
\end{eqnarray}  
where $a$ is the radiation constant,  $c$ is the speed of light, and $\kappa$ is the gas opacity. 
We model $\kappa$ as a function of the gas density $\rho$ and temperature $T$, including contributions from ${\rm H}^{-}$ bound-free opacity, free-free opacity, and electron scattering, which are important in stellar interiors. The detailed formula is given in Appendix~\ref{app1}.

We enhance the radiative diffusion coefficient by a factor of $f_{\rm col}$. This increases the luminosity $L$ and thus shortens the KH timescale $t_{\rm KH}\equiv |E_{\rm grav}|/L \propto f_{\rm col}^{-1}$, thereby accelerating the contraction. Here, we adopt $f_{\rm col}=500$, which is large enough to keep the computational time within an acceptable range, but small enough to ensure that the KH timescale does not become shorter than the other dynamical timescales (see also Appendix~\ref{app2}).

We restrict radiative diffusion to optically thick regions using a step function $f_{\rm limit}$, which sets $k_{\rm rad}$ to zero when the optical depth falls below a critical value, $\tau_{\rm cr}$. The optical depth is estimated as $\tau=\kappa\rho L_{\rm J}$. The parameter $\tau_{\rm cr}$ controls the location where the transported energy is released, as explained below. We adopt $\tau_{\rm cr}=200$, which lies within the transition region near the stellar surface, where $\tau$ drops steeply from $\sim 10^{6}$ to below unity. 
The resulting structure is insensitive to the exact choice of $\tau_{\rm cr}$ as long as it lies within this transition region.

We set the upper limit $k_{\rm max}$ in equation~(\ref{eq_kdiff}) as follows. To ensure stable integration of the diffusion term, we adopt a sub-timestep $\Delta t_{\rm diff}=0.1\,t_{\rm diff}$, where $t_{\rm diff}=p h^{2}/[(\gamma-1)T k_{\rm diff}]$ is the diffusion timescale across a cell size $h$. Near the stellar surface, however, this timescale becomes extremely short, making the calculation prohibitively expensive. We therefore impose an upper limit on the diffusion coefficient such that, at the finest resolved scale, $\Delta t_{\rm diff}$ does not fall below $\Delta t_{\rm hyd}/20$, where $\Delta t_{\rm hyd}$ is the hydrodynamical timestep. 
This condition yields
 \begin{eqnarray}
\label{eq_kmax}
k_{\rm max} =  \frac{2p h_{\rm min}^2}{(\gamma -1)T\Delta t_{\rm hyd}}.
\end{eqnarray}  
Although $k_{\rm max}$ depends on the maximum refinement level $l_{\rm max}$, we confirm in Appendix~\ref{app2} that the contraction behavior remains
unchanged regardless of $l_{\rm max}$ (Fig.~\ref{Fig_a2}).

For the transported energy to be ultimately extracted from the star, it needs to be released near the surface. In real protostars, the transported energy can be radiated away near the optically thin surface layers, where radiation decouples from the gas. To account for this energy-release process, we introduce a radiative cooling term defined as   
\begin{eqnarray}
\label{eq_qrad}
q_{\rm rad} = -\nabla \cdot \bm{F}_{\rm trans}.
\end{eqnarray}  
This cooling term is applied only in heated cells (i.e., $\nabla \cdot \bm{F}_{\rm trans}< 0$) within an energy-release region, defined by either $\tau \le \tau_{\rm cr}$ or $k_{\rm diff}=k_{\rm max}$. Elsewhere, we set $q_{\rm rad}=0$. Such a region naturally emerges near the surface (see Appendix~\ref{app2}). Since $q_{\rm rad}$ efficiently removes both the energy transported from the stellar interior and the accretion energy, this treatment is similar to the cold accretion approximation (e.g., \citealt{Palla_Stahler1993}; \citealt{Hartmann1997}; \citealt{Hosokawa2010}).

 In optically thin regions ($\tau <1 $), we prescribe the radiative cooling due to fluid elements as  
\begin{eqnarray}
\label{eq_cool}
q_{\rm cool} = 4\pi \int \rho \kappa_{\nu} B_{\nu} d\nu e^{-\tau} = ac\rho \kappa_{\rm P} T^{4}e^{-\tau},
\end{eqnarray}  
where $\nu$, $B_{\nu}$, and $\kappa_{\rm P}$ denote the frequency, the Planck function, and the Planck mean opacity, respectively. We assume isotropic radiation and use the relation for the emissivity, $\eta_{\nu}=\rho \kappa_{\nu} B_{\nu}$. The exponential factor accounts for attenuation by optical thickness. Note that this formula neglects radiative heating from the star. In Appendix~\ref{app2}, we present test calculations that demonstrate how these energy-extraction methods induce contraction in a non-rotating star-like object.
\begin{figure}
\begin{center}
\includegraphics[trim=430 1500 600 0, scale = 0.135, clip]{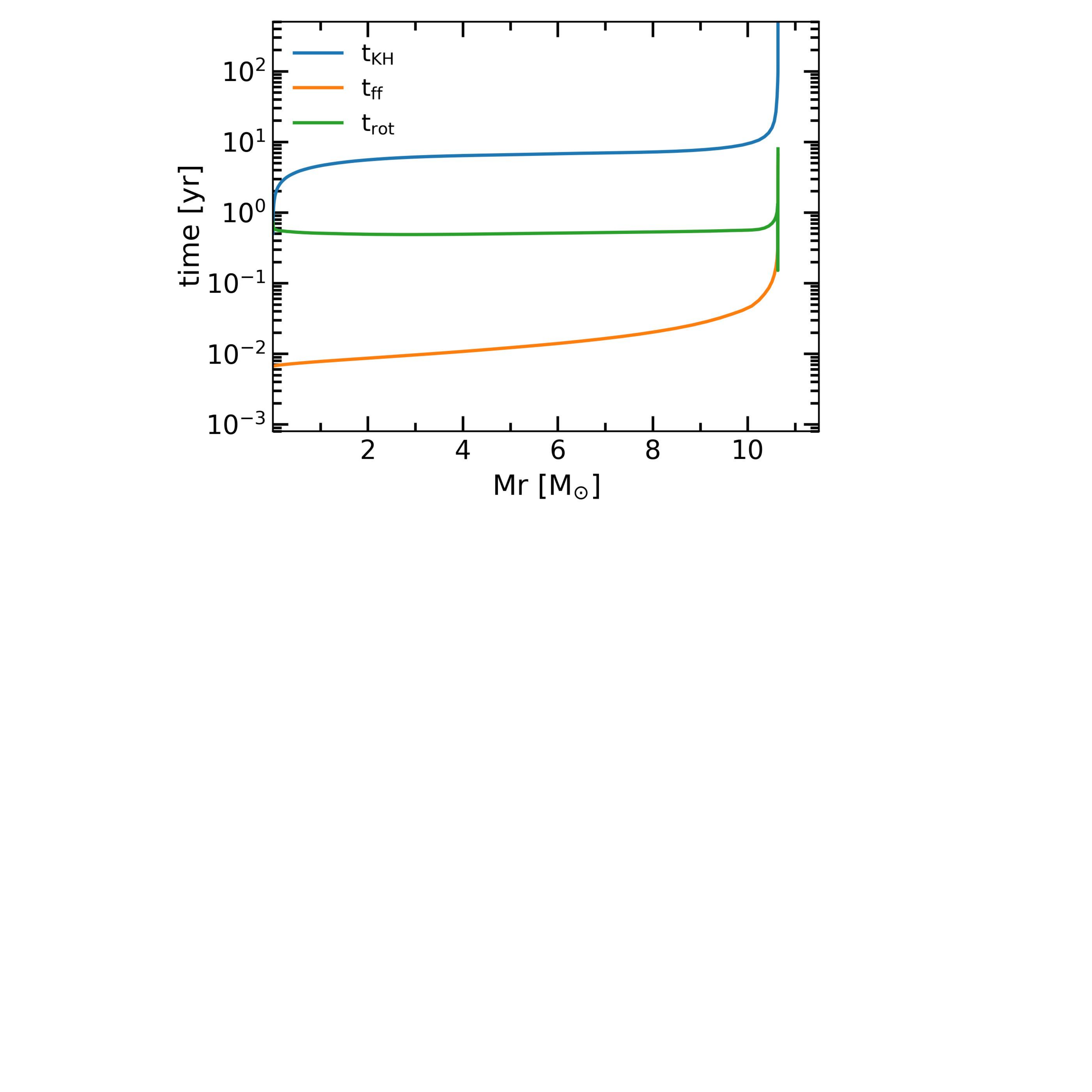}  
\end{center}
\caption{
Enclosed-mass profiles of KH timescale $t_{\rm KH}\equiv |E_{\rm grav}|/L$ (blue line), rotation timescale $t_{\rm rot}\equiv 2\pi/\Omega_{\rm star}$ (green line), and free-fall time $t_{\rm ff}$ (orange line) at the onset of contraction for $f_{\rm col}=500$. {Alt text: One color line graph with three lines.}
}
\label{fig2.1}
\end{figure}
\subsection{Initial Conditions}\label{sec2.3}
We initially set up a state near dynamical equilibrium consisting of a rotating star-like object with $M_{\rm star}=10\ M_{\odot}$.
The star-like object is modeled as a Lane-Emden sphere with a polytropic index of $n=1/(\gamma -1)=3/2$. 
We choose a central number density $n_{\rm H,c}=5\times10^{19}\ \rm cm^{-3}$ and a temperature $T_{\rm c}=6.2\times 10^{5}\ \rm K$, resulting in a stellar radius $R_{\rm star}=119\ R_{\odot}$, which corresponds to the radius of a swelling protostar just before the KH contraction (e.g., \citealt{Hosokawa2009}). 
The star-like object is an optically thick gas sphere, i.e., $\tau \gg 1$.
We impose rigid rotation about the z-axis with $\Omega_{\rm star}=0.17 \Omega_{\rm cr} $, where $\Omega_{\rm cr}$ is the angular velocity at which centrifugal force balances gravity at the stellar surface. 

We surround the star-like object with an accreting envelope characterized by a density profile $\rho_{\rm env} (r)=\rho_{\rm bnd}(r/r_{\rm bnd})^{-2}$, where $\rho_{\rm bnd}$ is the density at the boundary radius $r_{\rm bnd}=475\ R_{\odot }$. We set a constant accretion rate of $\dot{M}_{\rm acc}=0.1\ M_{\odot}/\rm yr$ by injecting gas from the outer boundary radius $r_{\rm bnd}$ with the free-fall velocity $v_{\rm ff}=(2GM_{\rm tot}/r_{\rm bnd})^{1/2}$ and density $\rho_{\rm bnd}=\dot{M}_{\rm acc}/(4 \pi r_{\rm bnd}^2 v_{\rm ff}(r_{\rm bnd}))$, where $M_{\rm tot}$ is the enclosed mass within $r_{\rm bnd}$. The injected gas also has a specific angular momentum $j_{\rm inj}=\Omega_{\rm bnd} R^2_{\rm bnd}$, where $R_{\rm bnd}$ is the equatorial radius at the boundary and $\Omega_{\rm bnd}=\Omega_{\rm star}(R_{\rm star}/R_{\rm bnd})^2$.

Fig.~\ref{fig2.1} shows the enclosed-mass profiles of the KH timescale $t_{\rm KH}$, the rotational timescale $t_{\rm rot}\equiv 2\pi /\Omega_{\rm star}$, and the free-fall timescale $t_{\rm ff}$ at the onset of contraction in the simulation with $f_{\rm col}=500$. We can clearly see that $t_{\rm KH} \simeq 5\ \rm{yr}$ is longer than both $t_{\rm rot}$ and $t_{\rm ff}$, ensuring that the contraction proceeds in a quasi-hydrostatic manner.  
\section{Results}\label{sec3}
We investigate quasi-hydrostatic contraction of a rotating, self-gravitating gas sphere (``star-like object'') by extracting the energy through radiative transfer, thereby mimicking the KH contraction of a protostar during the accretion phase.
First, we present the overall evolution of the star-like object based on the simulation with middle-resolution (section~\ref{sec3.1}). We then assess the robustness of our results by comparing simulations with different resolutions (section~\ref{sec3.2}). Finally, we discuss the difficulty of forming binary systems through the fission scenario (section~\ref{sec3.3}).
\subsection{Overall Evolution}\label{sec3.1}
The star-like object first undergoes radiatively driven quasi-hydrostatic contraction (section~\ref{sec3.1.1}). As contraction continues, its rotation approaches the break-up limit, eventually leading to material overflow from the stellar surface (section~\ref{sec3.1.2}). This overflow forms a torus-like, puffed-up disk around the star (section~\ref{sec3.1.3}).
\subsubsection{Contraction Phase}\label{sec3.1.1}
\begin{figure}
\begin{center}
\includegraphics[trim=430 50 600 160, scale = 0.12, clip]{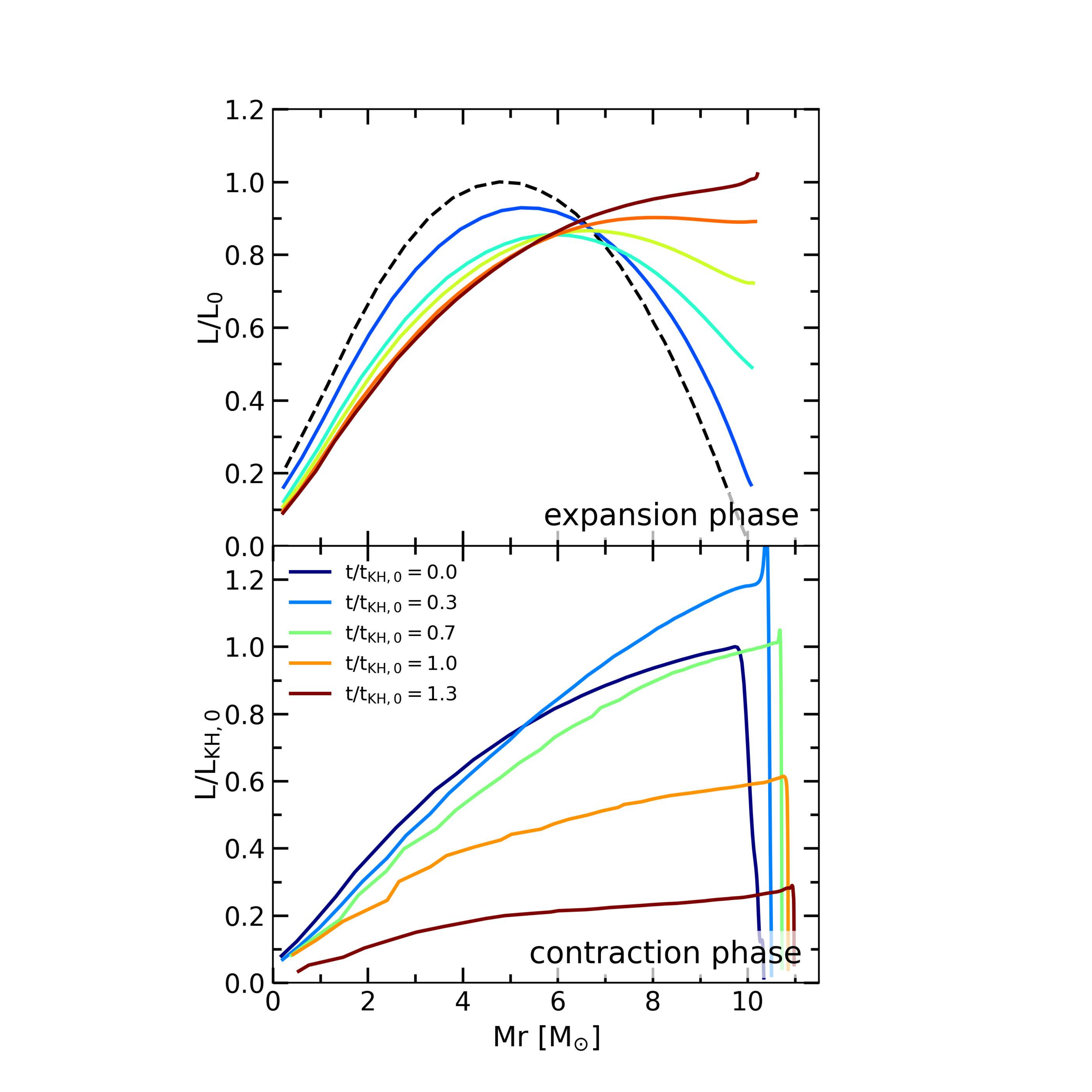}  
\end{center}
\caption{
Evolution of internal luminosity distribution before KH-like contraction (top panel) and during the contraction stage (bottom panel).
Luminosities are normalized by the maximum initial luminosity $L_{\rm 0}$ in the top panel and by the maximum luminosity at the onset of KH contraction $L_{\rm KH,0}$ in the bottom panel. In the top panel, the black dashed line indicates the initial profile, and the colored lines from blue to red show the time evolution until the onset of contraction. In the bottom panel, the colored lines represent the time evolution from the onset of contraction (blue) up to just before the onset of overflow (brown). 
{Alt text: Two line graphs showing internal luminosity distributions at different times as multiple lines.}
}
\label{fig3.1}
\end{figure}
\begin{figure*}
\begin{center}
\includegraphics[trim=0 580 450 250, scale = 0.2, clip]{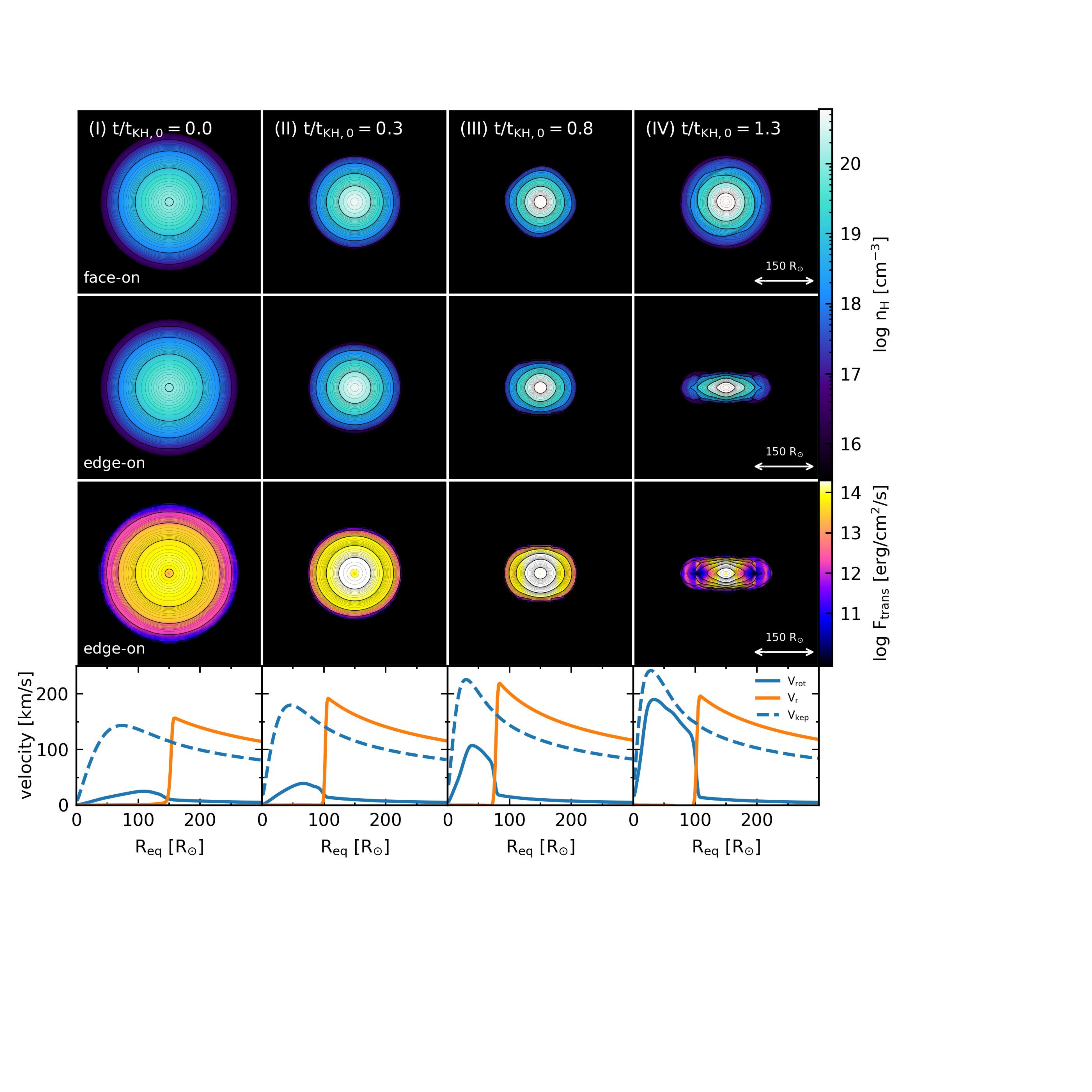}  
\end{center}
\caption{
Density slices of face-on (top row) and edge-on (second row) at stages (I) $t/t_{\rm KH,0}=0$, (II) $0.3$, (III) $0.8$, and (IV) $1.3$ ($t_{\rm KH,0}=5~{\rm yr}$), together with edge-on slices of the radiative energy-flux strength, $|\bm{F}_{\rm trans}|$. Black lines indicate isodensity contours. The bottom panel shows the radial profiles of the radial velocity $V_{\rm r}$ (orange solid), rotational velocity $V_{\rm rot}$ (blue solid), and the critical velocity $V_{\rm kep}$ (blue dashed) measured on the equatorial plane at each epoch, plotted as functions of the equatorial radius $R_{\rm eq}$.
{Alt text: Four stage snapshots with two density maps, one energy flux map, and one velocity line graph for each stage. Each stage of the maps spans 450 solar radii on a side.}
}
\label{fig3.2}
\end{figure*}
\begin{figure*}
\begin{center}
\includegraphics[trim=0 0 0 0, scale = 0.6, clip]{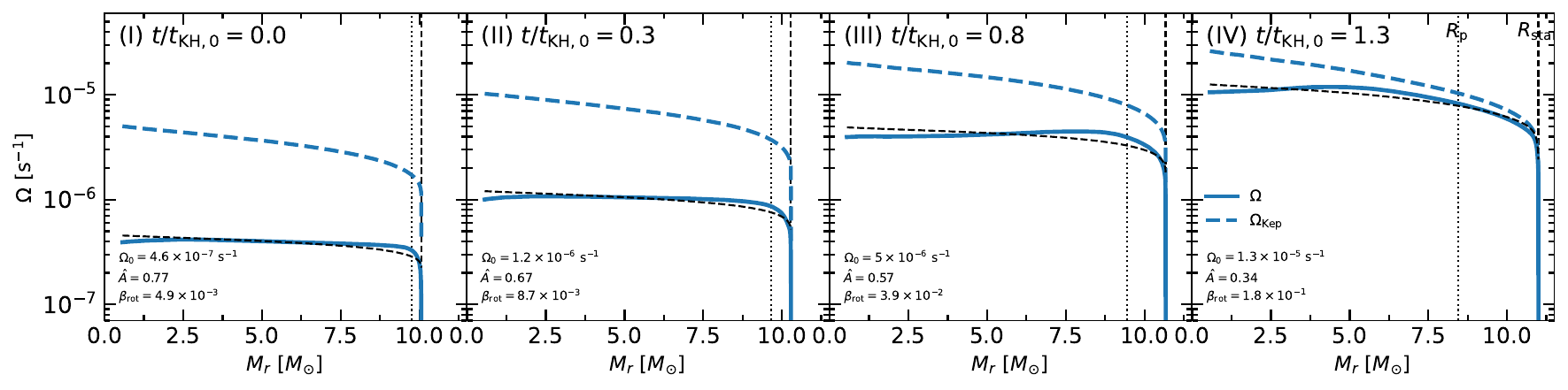}  
\end{center}
\caption{
Profiles of angular velocity (blue solid lines) and Keplerian angular velocity (blue dashed lines) as functions of enclosed mass at the same stages as in Fig.~\ref{fig3.2}. The vertical dotted and dashed lines indicate the enclosed masses at $R_{\rm p}$ and $R_{\rm star}$, respectively. The black dashed lines show the best-fit profiles, $\Omega=\Omega_0[A^2/(R^2+A^2)]^{3/4}$. The best-fit parameters $\Omega_0$ and $\hat{A}\equiv A/R_{\rm star}$, together with $\beta_{\rm rot}$, are given in each panel.
{Alt text: Four line graphs.}
}
\label{fig3.2.2}
\end{figure*}
\begin{figure}
\begin{center}
\includegraphics[trim=740 10 950 20, scale = 0.2, clip]{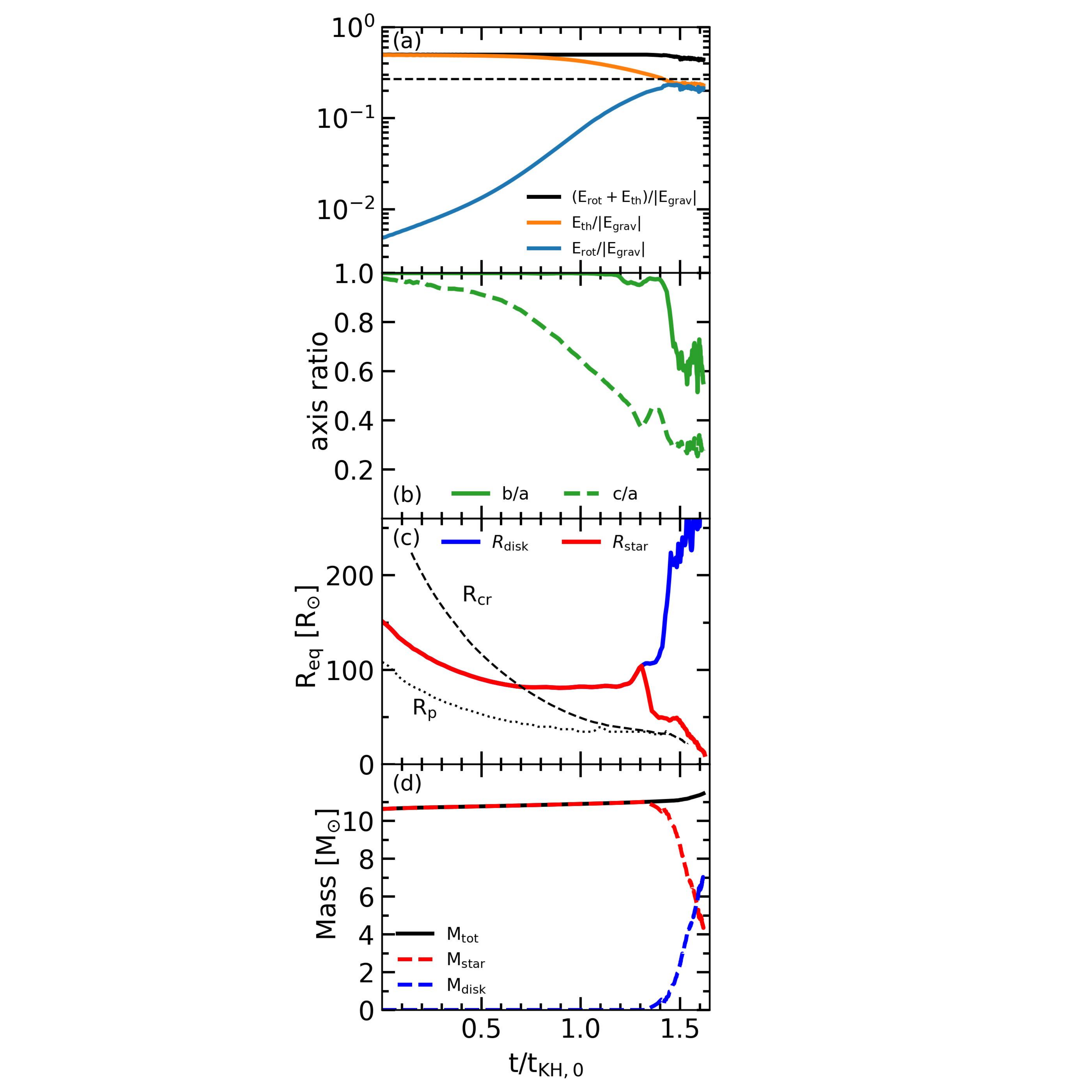} 
\end{center}
\caption{
Time evolution of stellar and disk properties, with time normalized by $t_{\rm KH,0}=5~{\rm yr}$. (a) Rotational-to-gravitational energy ratio, $\beta_{\rm rot}\equiv E_{\rm rot}/|E_{\rm grav}|$ (blue), thermal-to-gravitational energy ratio, $E_{\rm th}/|E_{\rm grav}|$ (orange), and their sum $(E_{\rm rot}+E_{\rm th})/|E_{\rm grav}|$ (black). The black dashed line indicates the classical critical value for high-$\beta$ bar-mode instability, $\beta_{\rm rot, d}=0.27$. (b) Axis ratios $b/a$ (green solid) and $c/a$ (green dashed), where $a$ and $b$ are equatorial major and minor axis lengths, and $c$ is the axis length along the rotation axis. (c) Stellar equatorial radius $R_{\rm star}$ (red), disk radius $R_{\rm disk}$ (blue), critical radius $R_{\rm cr}$ (black dashed; equation~\ref{eq_Rcr}), and radius of the peak rotational velocity $R_{\rm p}$ (black dotted). (d) Stellar mass $M_{\rm star}$ (red), disk mass $M_{\rm disk}$ (blue), and their sum (black).
{Alt text: Four line graphs.}
}
\label{fig3.3}
\end{figure}

Before the contraction phase begins, the star-like object briefly expands. This is because energy transported from the interior heats its outer layers when the Lane-Emden sphere is used as the initial condition. The top panel of Fig. \ref{fig3.1} shows the profiles of internal luminosity $L$ as a function of enclosed mass $M_{\rm r}$ from the start of the simulation (black dashed line) to the onset of contraction (red solid line). Since the initial luminosity profile has a peak (black dashed line), layers outside the peak are heated. As the opacity in these heated layers decreases according to $\kappa \propto T^{-3.5}$, radiative flux is enhanced and the luminosity peak shifts toward the surface (blue to red lines in the top panel of Fig.~\ref{fig3.1}). Such an expansion phenomenon is theoretically known to occur in actual accreting protostars as a result of luminosity waves (e.g., \citealt{Hosokawa2009}). 

As a result, the stellar object evolves into a structure that allows the entire star to lose energy. In our simulation, the contraction is artificially accelerated by enhancing the radiative flux by a factor of $500$. Note that this enhancement factor is chosen such that the KH timescale remains longer than the dynamical timescales (e.g., $t_{\rm rot}$ and $t_{\rm ff}$) throughout the contraction (Fig.~\ref{fig2.1}). Thus, the object can undergo quasi-hydrostatic contraction, as in the actual situation.
\begin{figure*}
\begin{center}
\includegraphics[trim=150 1550 500 250, scale = 0.21, clip]{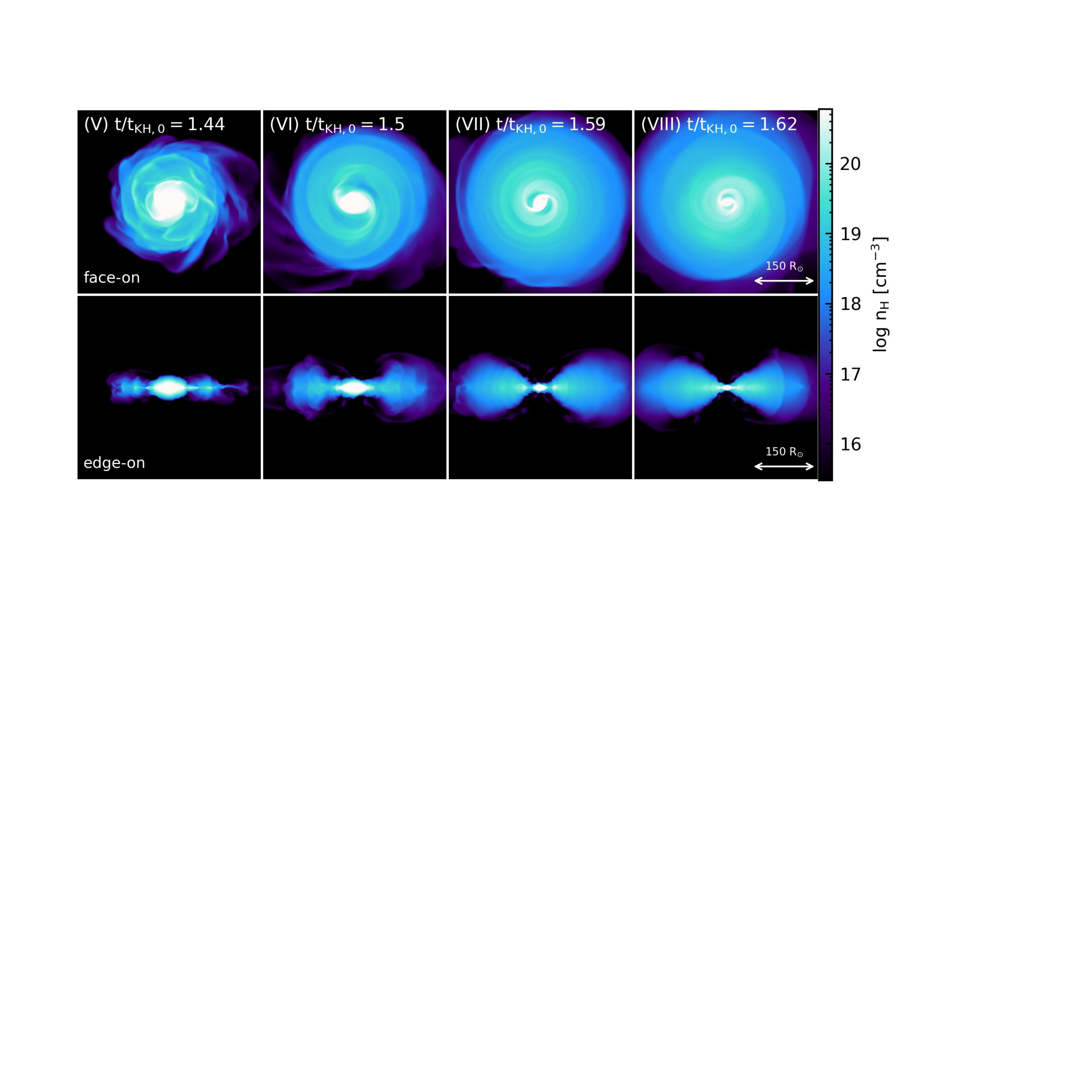}  
\end{center}
\caption{
Density slices of face-on (top row) and edge-on (bottom row) at stages (V)--(VIII) after the onset of overflow. The snapshots correspond to $t/t_{\rm KH,0}=1.44$, 1.50, 1.59, and 1.62, respectively, from left to right, where $t_{\rm KH,0}=5\ {\rm yr}$.
{Alt text: Eight density maps arranged in two rows and four columns. Each map spans 450 solar radii on a side.}
}
\label{fig3.4}
\end{figure*}

The top two rows of Fig.~\ref{fig3.2} show face-on and edge-on density slices from the onset of contraction (stage I) to just before overflow (stage IV). The time in each panel is normalized by the initial KH timescale, $t_{\rm KH,0}=5\ {\rm yr}$, and the black lines indicate isodensity contours. The stellar object initially contracts nearly spherically (stages I--II), but gradually becomes a spheroid flattened along the rotation axis (stages III--IV), owing to the increasing centrifugal support caused by spin-up.

In the bottom row of Fig.~\ref{fig3.2}, we show the radial profiles in the equatorial plane of the radial velocity $V_{\rm r}$ (orange solid line), the rotational velocity $V_{\rm rot}$ (blue solid line), and the Keplerian velocity $V_{\rm kep}$ (blue dashed line), as functions of the equatorial radius $R_{\rm eq}$. The Keplerian velocity is defined as the velocity at which the gravitational and centrifugal forces balance, $V_{\rm kep} \equiv (G M_{\rm r}/R_{\rm eq})^{1/2}$. At all stages, the rotational velocity profile has a peak at a radius $R_{\rm p}$. Inside $R_{\rm p}$, the stellar material rotates nearly rigidly, whereas outside $R_{\rm p}$ it exhibits differential rotation, with $V_{\rm rot}$ decreasing smoothly toward the stellar surface. 

In Fig.~\ref{fig3.2.2}, we also plot the enclosed-mass profiles of the angular velocity (blue solid lines) and Keplerian angular velocity (blue dashed lines) at the same evolutionary stages as in Fig.~\ref{fig3.2}. The vertical dotted and dashed lines mark the enclosed masses at $R_{\rm p}$ and $R_{\rm star}$, respectively.  
From this figure, we can clearly see that a large fraction of the stellar mass is enclosed within $R_{\rm p}$, amounting to $75 \%$ of the total mass even at the end of the contraction phase (stage IV). This means that most of the stellar mass rotates nearly rigidly during the contraction, whereas only a small fraction of the mass undergoes differential rotation.

As shown in the bottom panel of Fig.~\ref{fig3.2} and in Fig.~\ref{fig3.2.2}, the stellar object spins up as it contracts. This spin-up leads to an increase in the rotational-to-gravitational energy ratio, $\beta_{\rm rot}\equiv E_{\rm rot}/|E_{\rm grav}|$. Figure~\ref{fig3.3}(a) shows the time evolution of $\beta_{\rm rot}$ (blue line) as a function of time normalized by $t_{\rm KH,0}$. The orange and black lines are the thermal-to-gravitational energy ratio, $E_{\rm th}/|E_{\rm grav}|$, and the sum of the rotational and thermal contributions, $(E_{\rm rot}+E_{\rm th})/|E_{\rm grav}|$, respectively. During the contraction phase ($t/t_{\rm KH,0}<1.3$), $\beta_{\rm rot}$ increases monotonically, while the total energy ratio remains nearly constant at $(E_{\rm rot}+E_{\rm th})/|E_{\rm grav}|\simeq 0.5$.

The increase in $\beta_{\rm rot}$ reflects the growing importance of centrifugal support against gravity, which leads to a morphological transformation of the stellar object, as shown in Fig.~\ref{fig3.2}. To quantify this morphological evolution, Fig.~\ref{fig3.3}(b) shows the time evolution of the axis ratios $b/a$ and $c/a$, where $a$ and $b$ are the equatorial major and minor axes, and $c$ is the axis parallel to the rotation axis. The ratios $b/a$ and $c/a$ quantify the equatorial ellipticity and polar flattening, respectively. During contraction, $c/a$ decreases monotonically while $b/a$ remains close to unity, indicating a transformation into a spheroidal configuration. The deviation of $b/a$ from unity just before overflow ($1.2<t/t_{\rm KH,0}<1.3$) reflects the growth of non-axisymmetric perturbations.

Centrifugal support also affects the structure of the radiative energy flux by reducing the effective gravity.
The third row of Fig.~\ref{fig3.2} shows edge-on slices of the radiative energy-transport flux, 
$|\bm{F}_{\rm trans}|~{\rm [erg~cm^{-2}~s^{-1}]}$, from stages (I) to (IV), with black lines indicating isodensity contours.
In the equatorial plane, where centrifugal support becomes increasingly important, the temperature gradient becomes shallower and the radiative flux is consequently suppressed, as expected from the theory of gravitational darkening \citep{Zeipel1924}.
As a result, the internal energy begins to escape preferentially in the polar direction, as clearly seen in Fig.~\ref{fig3.2}.

The bottom panel of Fig.~\ref{fig3.1} shows the evolution of the internal luminosity profile during the contraction phase.
The luminosity initially increases as the temperature rises during the early, nearly spherical contraction ($t/t_{\rm KH,0}=0$ and $0.3$), but later decreases as centrifugal support becomes more important.
\subsubsection{Onset of Overflow}\label{sec3.1.2}
Overflow from the stellar surface starts just after stage (IV) in Fig.~\ref{fig3.2}, around $t/t_{\rm KH,0}\simeq1.3$. The onset of overflow can be understood by introducing a critical radius $R_{\rm cr}$ estimated by the Roche approximation. In the Roche model, the stellar mass $M_{\rm star}$ is assumed to be concentrated at the center, while the star rotates rigidly with angular velocity $\Omega_{\rm star}$. This approximation is reasonable, since protostars exhibit centrally concentrated mass distributions.
 In the co-rotational frame, the effective potential due to gravity and centrifugal force is given by
\begin{eqnarray}
\label{eq_Psi_eff}
\Psi_{\rm eff} = -\frac{GM_{\rm star}}{r}-\frac{1}{2}R^2\Omega_{\rm star}^2,
\end{eqnarray} 
where $r$ and $R$ are the radii in spherical and cylindrical coordinates, respectively.
The critical radius is defined as the location where the acceleration vanishes, i.e., $\nabla \Psi_{\rm eff}=0$, which gives
\begin{eqnarray}
\label{eq_Rcr}
R^3_{\rm cr} = \frac{G M_{\rm star}}{\Omega_{\rm star}^2}.
\end{eqnarray}  
If the material maintains rigid rotation, the surface material at $R>R_{\rm cr}$ becomes centrifugally unstable to outward displacement.
As the star spins up, $\Omega_{\rm star}$ increases and the critical radius $R_{\rm cr}$ decreases accordingly, reducing the region that can sustain rigid rotation.

Fig.~\ref{fig3.3}(c) shows the time evolution of characteristic radii: the stellar equatorial radius $R_{\rm star}$ (red), the critical radius $R_{\rm cr}$ (black dashed), and the radius of peak rotational velocity $R_{\rm p}$ (black dotted). The blue line shows the disk radius $R_{\rm disk}$, which is defined later in section~\ref{sec3.1.3}. The stellar angular velocity $\Omega_{\rm star}$ in equation~(\ref{eq_Rcr}) is calculated by averaging over the rigidly rotating region, i.e., $R<R_{\rm p}$. Initially, $R_{\rm cr}$ is much larger than $R_{\rm star}$, indicating that centrifugal support is negligible.

As contraction proceeds, $R_{\rm cr}$ decreases and reaches $R_{\rm star}$ at $t/t_{\rm KH,0}\simeq 0.7$.
After $R_{\rm cr}$ becomes smaller than $R_{\rm star}$, the contraction of $R_{\rm star}$ is suppressed by centrifugal support. Since the surface material at $R>R_{\rm cr}$ rotates differentially (bottom panels of Fig.~\ref{fig3.2}), it does not undergo significant outward displacement by centrifugal force.

As the star spins up further, $R_{\rm cr}$ reaches the peak radius $R_{\rm p}$ at $t/t_{\rm KH,0}\simeq 1.3$ (Fig.~\ref{fig3.3}c), making the surface material susceptible to outward displacement. At the same time, non-axisymmetric perturbations begin to grow, as indicated by the deviation of $b/a$ from unity (Fig.~\ref{fig3.3}b), and develop into outward-propagating density waves visible in the face-on density slice at stage (IV) in Fig.~\ref{fig3.2}. These perturbations push the surface material outward, thereby triggering overflow before $V_{\rm rot}$ reaches $V_{\rm kep}$ (bottom panel of stage IV in Fig.~\ref{fig3.2}). 

As shown in Fig.~\ref{fig3.3}(a), overflow begins before $\beta_{\rm rot}$ reaches the classical high-$\beta$ instability threshold, $\beta_{\rm rot,d}\simeq 0.27$ (black dashed line; e.g., \citealt{Chandrasekhar1969}). Although the stellar object already satisfies the nominal condition for the low-$\beta$ dynamical instability, $\beta_{\rm rot}\gtrsim 0.01$, this instability does not develop prominently in our simulation. This is likely because most of the stellar mass remains close to rigid rotation, as seen in Fig.~\ref{fig3.2.2}. To quantify the degree of differential rotation, we fit the angular-velocity profiles with the Kepler-like rotation law adopted by \citet{Shibata2003}, $\Omega=\Omega_0[A^2/(R^2+A^2)]^{3/4}$; the best-fit values of $\Omega_0$ and $\hat{A}\equiv A/R_{\rm star}$ are shown in each panel. \citet{Shibata2003} showed that the low-$\beta$ instability develops for strong differential rotation with $\hat{A}\lesssim 0.3$, whereas the stellar object in our simulation generally has $\hat{A}>0.3$. 
By stage (IV), however, $\hat{A}$ decreases to $\sim0.3$, and a bar-like structure emerges shortly before overflow (Fig.~\ref{fig3.2} or Fig.~\ref{fig3.3}b). This suggests that a low-$\beta$ bar-mode instability may be developing, but the resulting overflow limits the further growth of the bar mode.
\begin{figure}
\begin{center}
\includegraphics[trim=850 0 1000 0, scale = 0.23, clip]{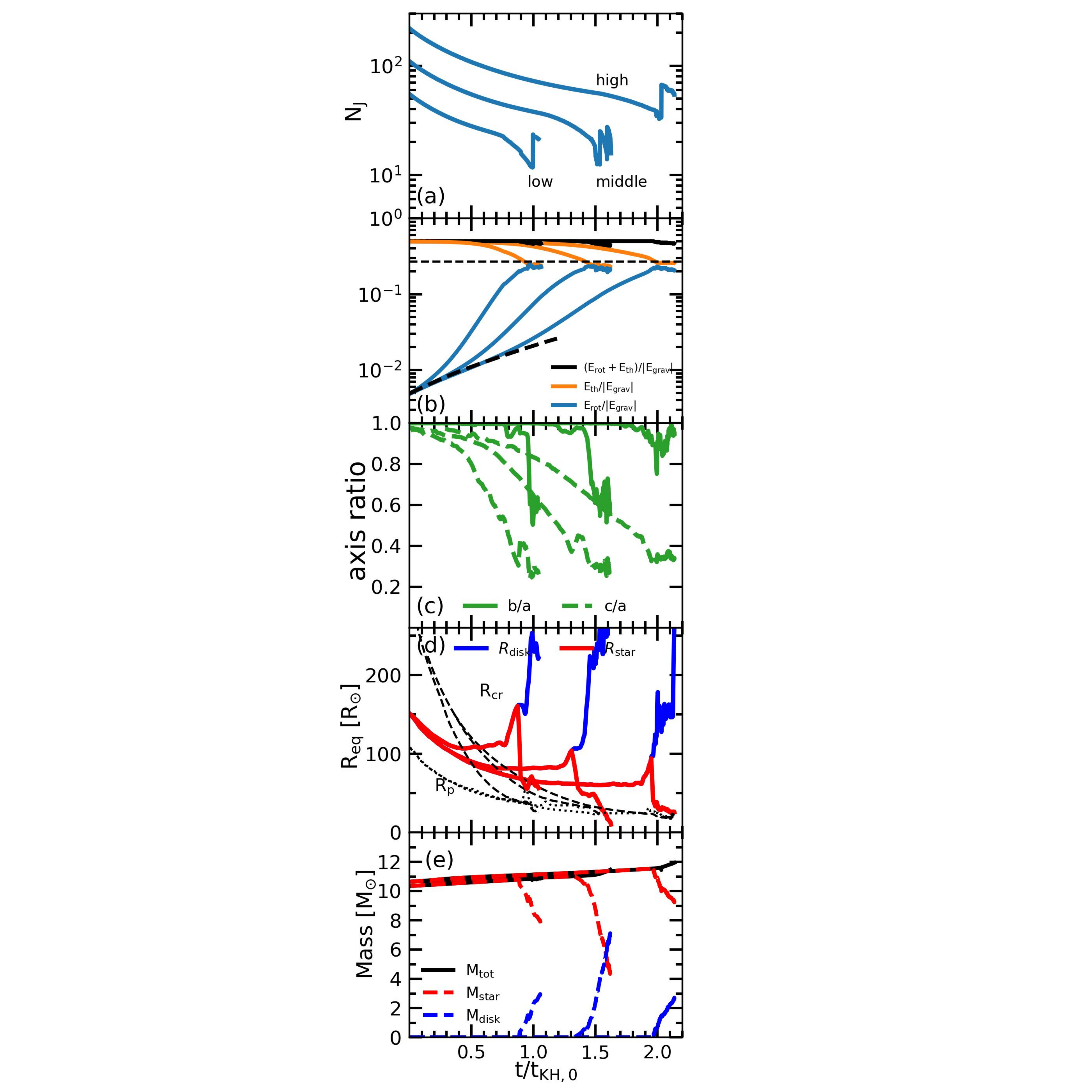}
\end{center}
\caption{Same as Fig.~\ref{fig3.3}, but for three different resolution cases; panel (a) shows the Jeans number at the center. The fiducial case shown in section~\ref{sec3.1} corresponds to the middle-resolution case. The black dashed line in panel (b) indicates the expected evolution of $\beta_{\rm rot}$ under angular-momentum conservation, assuming weak centrifugal support.
{Alt text: Five line graphs comparing three resolution cases.}
}
\label{fig6}
\end{figure}
 \subsubsection{Overflow Phase}\label{sec3.1.3}
Fig.~\ref{fig3.4} shows face-on and edge-on density slices after the onset of overflow.
The ejected material forms a Keplerian disk around the star-like object. As a result, the system separates into two distinct components: a central rotating stellar region and an outer Keplerian disk. Here, the disk is defined as the region where the centrifugal force exceeds $90\%$ of the gravitational force, as indicated by the blue line in Fig.~\ref{fig3.3}(c), while the remaining inner region is referred to as the stellar object.

The edge-on slices show that the disk develops a vertically inflated, torus-like structure. Heating by gas accretion and density-wave-driven shocks helps maintain the inflated structure. This vertical inflation is partly attributable to our treatment, in which the disk is assumed to be optically thick.  Nevertheless, simulations that include radiative transfer have reported similar optically thick inner-disk structures smoothly connected to protostars (e.g., \citealt{Ahmad2024}; \citealt{Kimura2026}).

After the onset of overflow ($t/t_{\rm KH,0}>1.3$), the central object rapidly develops a bar-like morphology, as indicated by the sharp decrease in $b/a$ in Fig.~\ref{fig3.3}(b). This non-axisymmetric stellar structure gravitationally couples with the disk and excites density waves, thereby driving continuous mass transfer from the central rotating star to the disk. A similar star--disk coupling has been discussed as a mechanism for protostellar spin-down and angular-momentum transfer (e.g., \citealt{Lin2011}).

Fig.~\ref{fig3.3}(d) shows the time evolution of the masses of the stellar object and the disk, indicated by the red and blue lines, respectively. The stellar mass rapidly decreases, while the disk mass increases. Even after the disk mass exceeds the stellar mass, mass transfer continues, and the disk does not become gravitationally unstable. This is because the disk temperature remains high enough to suppress gravitational instability.

 Because this mass transfer also carries angular momentum away from the stellar object, the growth of $\beta_{\rm rot}$ ceases after the onset of overflow.
As shown in Fig.~\ref{fig3.3}(a), $\beta_{\rm rot}$ saturates at $\sim 0.24$, while $E_{\rm rot}$ remains comparable to $E_{\rm th}$. This suggests that overflow prevents the stellar object from spinning up further toward the threshold for the classical high-$\beta$ dynamical instability during KH contraction. 

\subsection{Resolution Dependence}\label{sec3.2}
In this section, we examine how the results presented in section~\ref{sec3.1} depend on spatial resolution and assess the robustness of our findings. 
Fig.~\ref{fig6}(a) shows the time evolution of the Jeans number at the center $N_{\rm J}$. The middle-resolution run presented in section~\ref{sec3.1} is shown by the middle line, while the upper and lower lines correspond to runs with twice and half the spatial resolution, respectively. We add the refinement levels such that $N_{\rm J}$ remains above $\simeq 10$ in the low- and middle-resolution runs, and above $\simeq 30$ in the high-resolution run. Fig.~\ref{fig6}(b)--(e) are the same as Fig.~\ref{fig3.3}, but together with the low- and high-resolution cases.

Fig.~\ref{fig6}(b) shows that the increase in $\beta_{\rm rot}$ during contraction is faster at lower resolution (blue lines). This behavior is caused by numerical angular-momentum generation associated with discretization errors, which becomes more significant at lower resolution. For comparison, we also plot the expected evolution of $\beta_{\rm rot}$ under angular-momentum conservation, assuming weak centrifugal support (black dashed line).
\footnote{To estimate the evolution of $\beta_{\rm rot}$, we assume spherical contraction with $R(t)=R_0\exp(-2t/t_{\rm KH,0})$ (Appendix~\ref{app2}) and account for the growth of stellar mass $M(t)$ and angular momentum $J(t)$ through accretion. We then obtain $\beta_{\rm rot}(t)=7J(t)^2/[12k_I GM(t)^3R(t)]$, where $k_I\simeq 0.2$ is the dimensionless moment-of-inertia coefficient.} 
The discrepancy between the numerical results and this prediction increases as contraction proceeds.
However, the rotational energy remains below the thermal energy (orange lines) in all resolution cases, limiting $\beta_{\rm rot}$ to $\lesssim 0.25$ even after overflow.
Therefore, these results suggest that the stellar object cannot spin up beyond the classical high-$\beta$ instability threshold $\beta_{\rm rot,d}$ through KH contraction.

Fig.~\ref{fig6}(c) shows the evolution of the stellar morphology, characterized by the equatorial ellipticity $b/a$ (solid lines) and the polar flattening $c/a$ (dashed lines). The stellar shape is determined by an equilibrium among gravity, pressure-gradient forces, and centrifugal forces. Indeed, at fixed $\beta_{\rm rot}$, the values of $c/a$ are nearly identical among the three resolution runs, indicating that the polar flattening is mainly controlled by rotation. Because spin-up proceeds more rapidly at lower resolution, the polar flattening also develops earlier in the lower-resolution runs. 

Independently of resolution, $b/a$ begins to deviate from unity at $\beta_{\rm rot}\simeq 0.14$, indicating the growth of internal non-axisymmetric perturbations. As discussed in Section~\ref{sec3.3}, this value approximately corresponds to the bifurcation point toward the Jacobi sequence. After the onset of overflow, the low- and middle-resolution runs continue to rotate with a bar-like structure, maintaining $b/a\sim 0.6$. In contrast, in the high-resolution run, $b/a$ initially decreases to $\sim 0.8$ but later settles at $b/a\simeq 0.9$--$0.95$. The tendency for higher resolution to suppress the bar mode further argues against the fission scenario.

Fig.~\ref{fig6}(d) shows the evolution of the stellar radius (red lines) and disk radius (blue lines). At lower resolution, where spin-up proceeds more rapidly, centrifugal support halts the decrease in the equatorial radius at an earlier stage and triggers overflow earlier. As a result, the size of the stellar object after overflow differs among the resolution runs. Nevertheless, the overall evolutionary sequence is independent of resolution: non-axisymmetric perturbations grow shortly before overflow, the stellar radius temporarily expands, material overflows from the stellar surface, and the system separates into stellar and disk components.

Fig.~\ref{fig6}(e) shows the evolution of the stellar mass (red lines) and disk mass (blue lines). Mass transfer from the stellar object to the disk occurs at all resolutions. The mass-transfer rate is higher at lower resolution, because the artificially enhanced bar-mode structure drives stronger density waves. Nevertheless, sustained mass transfer also occurs in the high-resolution run.

In summary, the spin-up timescale depends on numerical resolution because of artificial angular-momentum generation, and therefore the detailed evolution, including the amplitude of the bar-like deformation, is not fully converged. However, the overflow occurs before the stellar object reaches the classical high-$\beta$ instability threshold, regardless of the resolution.
\begin{figure}
\begin{center}
\includegraphics[trim=260 0 310 0, scale = 0.46, clip]{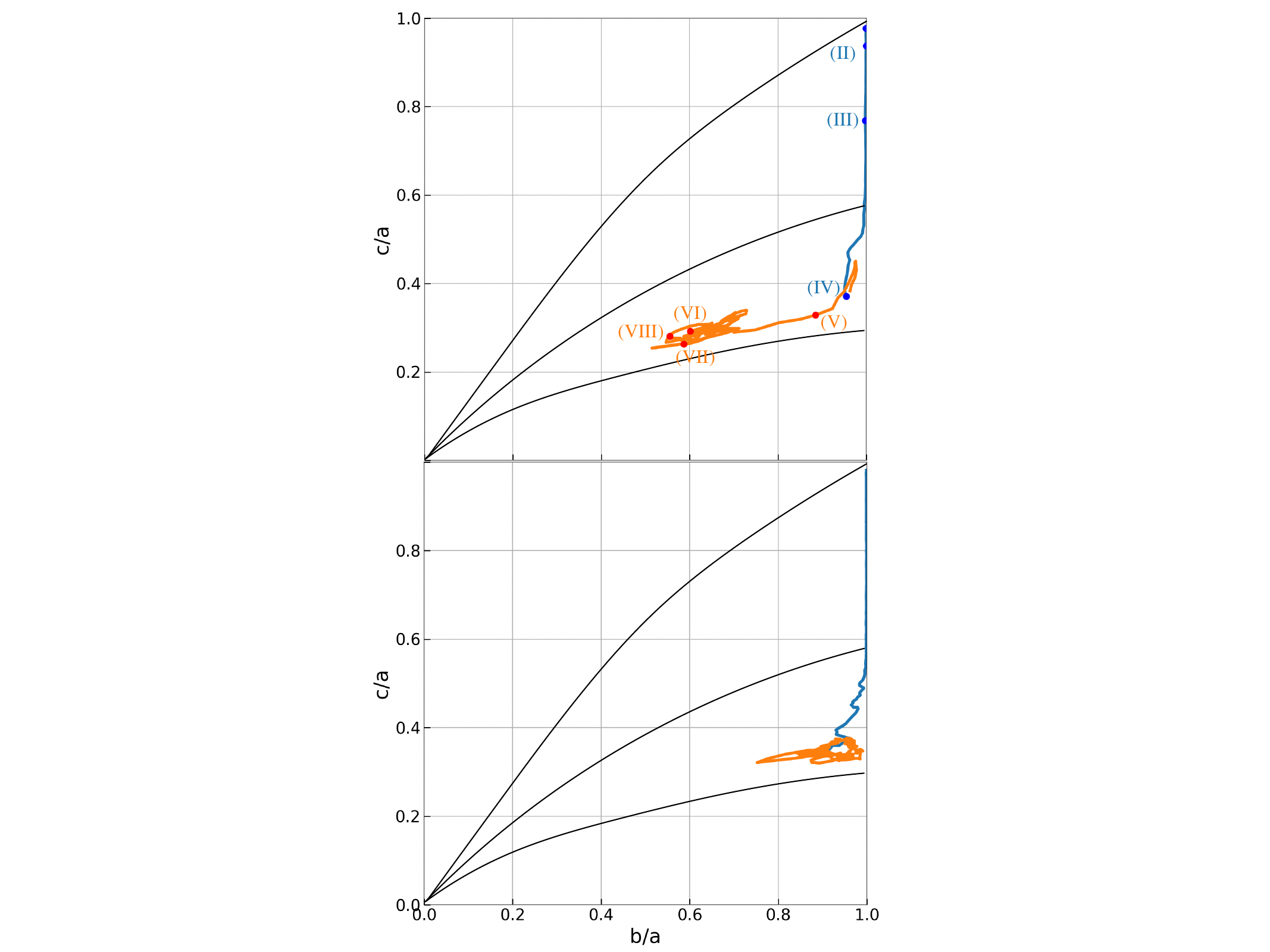}  
\end{center}
\caption{
Evolutionary tracks of the star-like object in the $b/a$--$c/a$ plane, where $a$ and $b$ are the equatorial major and minor axes, respectively, and $c$ is the axis along the rotation axis. The top and bottom panels show the middle- and high-resolution cases, respectively. Blue and orange lines indicate the contraction and overflow phases, respectively. Circular markers in the top panel indicate stages (I)--(VIII), shown in Figs.~\ref{fig3.2} and \ref{fig3.4}. 
Black solid, dashed, and dotted lines represent the upper self-adjoint, Jacobi-Dedekind, and lower self-adjoint sequences of Riemann S-type ellipsoids, respectively \citep{Chandrasekhar1969,Lebovitz1972,Lebovitz1974}.
{Alt text: Two line graphs.}
}
\label{fig3.5}
\end{figure}
\subsection{Implication for the Fission Scenario}\label{sec3.3}
Finally, we compare our results with the classical fission scenario discussed in previous studies. For this purpose, we show the evolutionary track of the star-like object in the $(b/a$-$c/a)$ plane shown in Fig.~\ref{fig3.5}. The upper and lower panels are the middle- and high-resolution cases, respectively. The blue and orange lines represent the evolutionary tracks during the contraction phase and the overflow phase, respectively. The circular markers in the upper panel correspond to stages (I)--(VIII) shown in Figs.~\ref{fig3.2} and \ref{fig3.4}. The three black curves indicate the sequences of Riemann S-type ellipsoids (\citealt{Chandrasekhar1969}; \citeauthor{Lebovitz1972} \citeyear{Lebovitz1972}, \citeyear{Lebovitz1974}): from top to bottom, the upper self-adjoint sequence, the Jacobi-Dedekind sequence, and the lower self-adjoint sequence.

According to the equilibrium-sequence calculations of \citet{Lebovitz1972,Lebovitz1974}, which were applied to protostellar evolution during KH contraction, a rotating star initially evolves along the spheroidal sequence, moving nearly vertically at $b/a\simeq1$ toward smaller $c/a$. If viscosity inside the protostar is efficient, the system bends at the bifurcation point toward the Jacobi sequence. In contrast, Lebovitz assumed that protostellar viscosity is negligible; in this case, the system continues to evolve along the spheroidal sequence until it reaches the bifurcation point with the lower self-adjoint sequence.
Around this bifurcation point, non-axisymmetric dynamical instabilities are expected to develop, causing a rapid transition to the ellipsoidal sequence on a dynamical timescale. Subsequent cooling-induced contraction then drives the system along this sequence toward $b/a\to0$, which was interpreted as leading to fission.

Our simulations show that the overall evolutionary path is qualitatively consistent with this classical picture up to a certain stage. During the contraction phase (blue line), the system evolves along the $b/a=1$ line toward smaller $c/a$. Near the bifurcation point toward the Jacobi sequence, perturbations inside the stellar object begin to grow, slightly displacing it from $b/a=1$, although it still roughly follows the spheroidal sequence. We emphasize that this early evolutionary path is almost independent of numerical resolution.
 
 After entering the overflow phase (orange line), the stellar object rapidly shifts leftward in the $(b/a$--$c/a)$ plane. Interestingly, although the star-like object is a compressible fluid, its trajectory closely follows the lower self-adjoint sequence, which is derived for incompressible fluids. However, the subsequent evolution departs from the classical fission scenario. Continuous overflow driven by spiral arms or density waves transports mass and angular momentum from the stellar object to the disk. This process self-regulates the spin-up and prevents the system from exceeding $\beta_{\rm rot}\simeq 0.25$ (Fig.~\ref{fig3.3}a). As a result, we find no evidence that the system evolves toward $b/a\to0$.
 
 Fig.~\ref{fig3.5} further shows that the final configuration depends on numerical resolution, with higher-resolution runs settling at larger values of $b/a$, closer to unity. Taken together, the self-regulation of spin-up by overflow and the weaker bar-like deformation at higher resolution suggest that spin-up during KH contraction alone may not be sufficient to produce fission through the classical pathway.
\section{Summary and discussion}\label{sec4}
We have performed 3D hydrodynamical simulations of a rotating star-like object undergoing KH-like contraction driven by radiative energy loss. We have investigated whether such an object, spun up toward the critical rotation limit during contraction, can split into two components and form a close binary, as predicted by the classical fission scenario. For the first time, this study revisits the fission scenario based on multidimensional hydrodynamic simulations that self-consistently follow the radiative-cooling-driven contraction and spin-up of a rotating object toward the critical rotation limit.

Our simulations reveal the following evolutionary picture. The contracting object initially spins up along the spheroidal sequence.  As it approaches the rotational break-up limit, non-axisymmetric perturbations push the surface material outward, triggering overflow. This occurs before the rotation parameter, $\beta_{\rm rot}\equiv E_{\rm rot}/|E_{\rm grav}|$, reaches the critical value for the classical high-$\beta$ bar-mode instability, $\beta_{\rm rot,d}\simeq 0.26$--$0.28$. The low-$\beta$ instability driven by strong differential rotation is not clearly identified because most of the stellar mass remains close to rigid rotation. However, the enhanced differential rotation shortly before overflow may be responsible for the emerging non-axisymmetric perturbations. After the disk forms, star--disk coupling excites density waves that continuously transport mass and angular momentum outward. This self-regulates the spin-up and keeps $\beta_{\rm rot}<0.25$ as contraction proceeds, preventing the object from evolving toward fission. Instead, the final outcome is sustained mass loss from the central stellar object.

The evolution obtained in our simulations depends quantitatively on numerical resolution, as shown in section~\ref{sec3.2}. Nevertheless, the overall evolutionary pathway, including the onset of overflow before the classical high-$\beta$ instability, is consistently reproduced across the numerical resolutions explored here. Moreover, the weaker bar-like deformation at higher resolution further suggests that fission through the classical pathway may be difficult to achieve. However, we still cannot rule out the possibility that numerically generated angular momentum partly contributes to sustaining the overflow. To clarify this issue, future simulations using spherical coordinates, which are better suited for conserving angular momentum in rotating systems, will be necessary.

The evolutionary pathway found in this study is based on a single model with a fixed accretion rate and initially rigid rotation. Nevertheless, unless the initial rotation is very slow, KH contraction is expected to trigger overflow, as seen in our simulations. However, if the star has strong differential rotation, low-$\beta$ bar-mode instabilities may cause substantial stellar deformation before overflow, potentially leading to a different evolutionary pathway. Different accretion rates could also alter the stellar structure and subsequent evolution. In addition, our artificially accelerated contraction using $f_{\rm col}$ does not fully capture the stellar mass growth accompanying KH contraction in real protostars. Therefore, whether fission could occur under such different physical conditions remains unclear and requires further simulations covering a wider range of parameters.

Another important caveat is that our simulations do not include magnetic fields. Real protostars are expected to possess magnetic fields, which can regulate their spin evolution through angular momentum transport mechanisms such as disk locking (e.g., \citealt{Ghosh_Lamb1979}; \citealt{Camenzind1990}; \citealt{Koenigl1991}), accretion-powered stellar winds (e.g., \citealt{Matt_Pudritz2005}), conical disk winds (e.g., \citealt{Lovelace1999}; \citealt{Romanova2009}), magnetospheric ejections (e.g., \citealt{Zanni_Ferreira2013}), and failed magnetospheric winds (e.g., \citealt{Takasao2025}). However, these efficiencies depend on the magnetic field strength and configuration. It therefore remains an open question whether magnetic effects can suppress spin-up during the KH contraction. Future magnetized simulations are needed to examine how magnetic fields affect the spin-up of the stellar object.

Furthermore, our current simulations focus on a single, isolated star. However, many stars, particularly massive ones, form as binary systems. In such systems, the overflowed gas may not simply join a circumstellar disk but instead be transferred to the companion. This mass transfer could affect binary properties such as the mass ratio, stellar spin, and orbital separation. Therefore, it would be interesting to extend our investigation to KH contraction in binary systems to understand the broader implications for stellar and binary evolution.

\section*{Acknowledgments}
The authors would like to thank Drs. Kazutaka Kimura, Kazuyuki Sugimura, and Masayuki Fujimoto for fruitful discussions and useful comments. KES is supported by the Japan Society for the Promotion of Science (JSPS) Overseas Research Fellowships. The numerical simulations were carried out on the HPE Cray XD2000 supercomputer at the Center for Computational Astrophysics (CfCA), National Astronomical Observatory of Japan, and on the Cray XC40 at the Yukawa Institute for Theoretical Physics, Kyoto University.
\appendix

\section{Formulation of the opacity}\label{app1}
\begin{figure}
\begin{center}
\includegraphics[trim=0 70 35 100, scale = 0.53, clip]{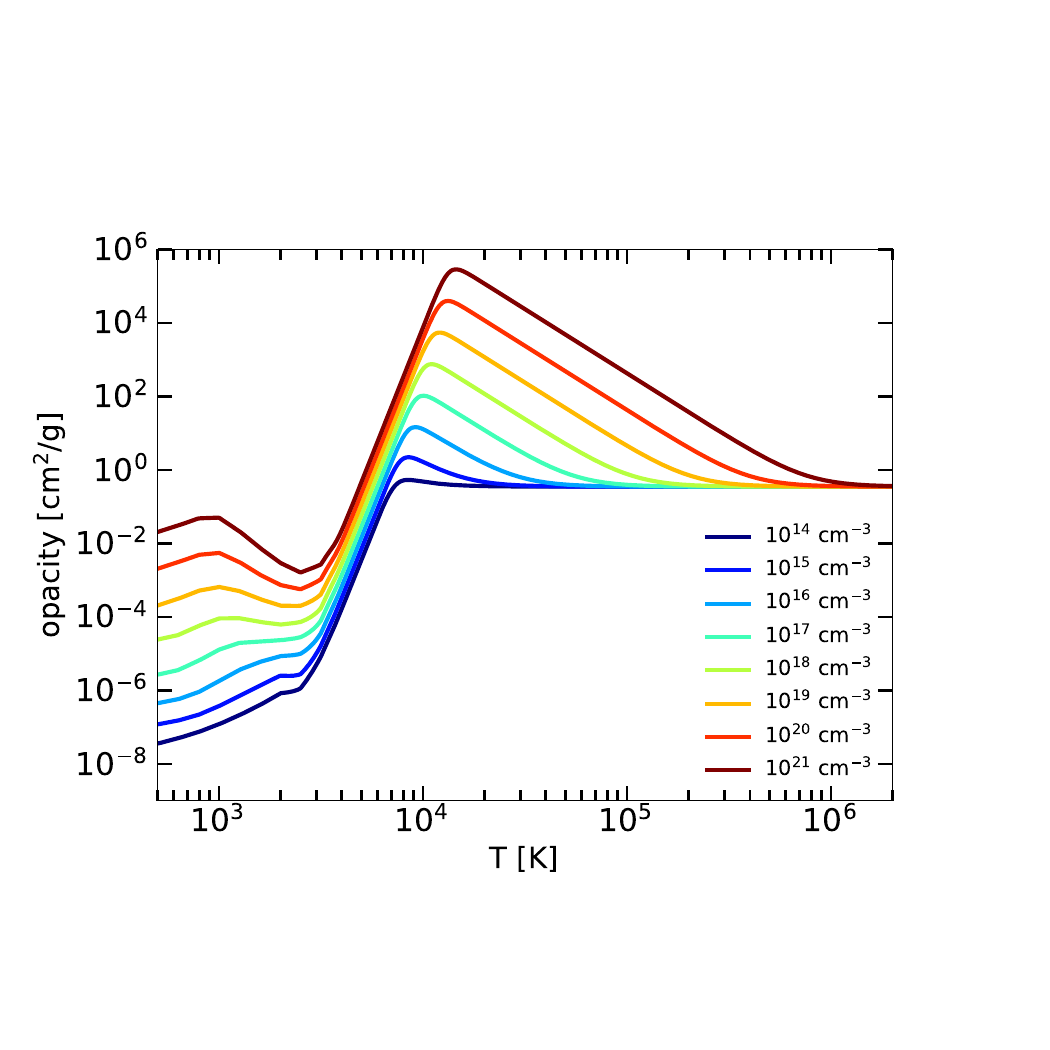}  
\end{center}
\caption{
Total opacity $\kappa$, defined by equation~(\ref{eq_opac}), as a function of gas temperature $T$ for different gas number densities,
$n_{\rm H} = 10^{14}, 10^{15}, \ldots, 10^{21}\ {\rm cm^{-3}}$.
{Alt text: One line graph with multiple opacity profiles.}
}
\label{Fig_opac}
\end{figure}

We adopt a simple analytic formula for the opacity given by 
\begin{eqnarray}
\label{eq_opac}
\kappa(\rho, T) = \kappa_{\rm P} + \left[ \kappa_{\rm H^{-}}^{-1} + \left( \kappa_{\rm ff}+\kappa_{\rm e} \right)^{-1} \right]^{-1},
\end{eqnarray}
where $\kappa_{\rm H^{-}}$, $\kappa_{\rm ff}$, and $\kappa_{\rm e}$ denote the
${\rm H^{-}}$ bound-free opacity, the free-free opacity, and the electron-scattering opacity, respectively.
These are given by 
\begin{eqnarray}
\label{eq_opac_h}
\kappa_{\rm H^{-}} =
3 \rho^{0.3}
\left( \frac{T}{5000\,{\rm K}} \right)^{14}
\ {\rm cm^2\,g^{-1}},
\end{eqnarray}  
for the ${\rm H^{-}}$ bound-free opacity (\citealt{Lenzuni1991}), 
\begin{eqnarray}
\label{eq_opac_bf}
\kappa_{\rm ff} =
3.7\times10^{22}
\left( X+Y \right)
\left( 1+X \right)
\rho T^{-3.5}
\ {\rm cm^2\,g^{-1}},
\end{eqnarray}
for the free-free opacity (\citealp{Hayashi1962}), and
\begin{eqnarray}
\label{eq_opac_e}
\kappa_{\rm e} =
0.2\left( 1+X \right)
\ {\rm cm^2\,g^{-1}},
\end{eqnarray}
for the electron-scattering opacity. Here, $ X=0.75$ and $Y=0.25$ are the hydrogen and helium mass fractions, respectively. $\kappa_{\rm P}$ is the Planck mean opacity for metal-free gas, which we take from the opacity table calculated by \citet{Matsukoba2019}. Note that it mainly affects the temperature structure of the optically thin envelope and has little impact on the stellar structure. Fig.~\ref{Fig_opac} shows the total opacity $\kappa$, defined by equation~(\ref{eq_opac}), as a function of gas temperature $T$. The different colored lines correspond to different gas number densities, $n_{\rm H} = 10^{14},\ 10^{15},...,\ 10^{21}\ \rm cm^{-3}$.
\begin{figure}
\begin{center}
\includegraphics[trim=650 0 900 0, scale = 0.19, clip]{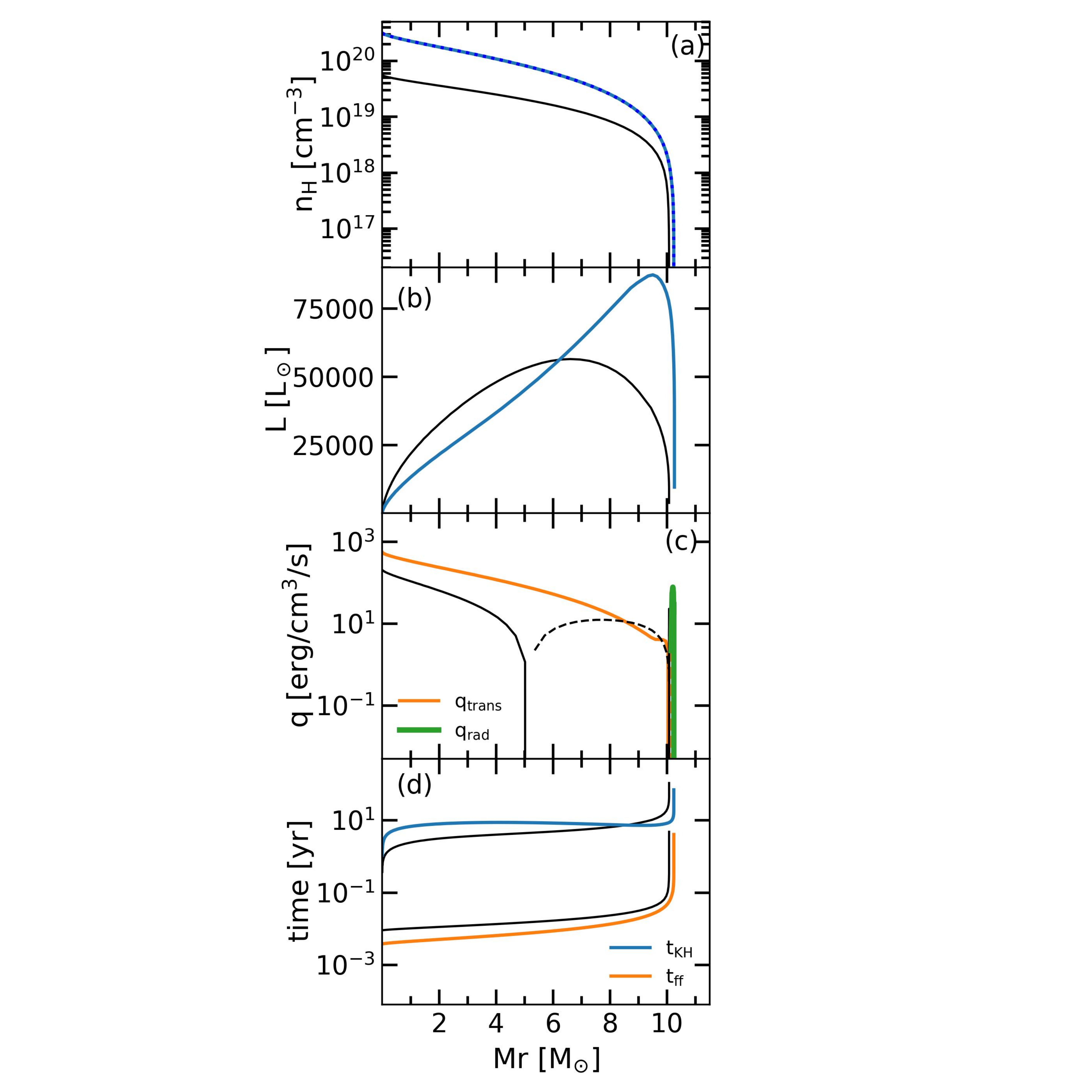}  
\end{center}
\caption{
Enclosed-mass profiles of (a) the number density, (b) the internal luminosity $L\simeq 4\pi r^2F_{\rm trans}$, (c) the cooling/heating rates $q_{\rm trans}=\nabla \cdot \bm{F}_{\rm trans}$ and $q_{\rm rad}$, and (d) the KH timescale $t_{\rm KH}\equiv |E_{\rm grav}|/L$, for the middle-resolution case with $f_{\rm col}=500$. The black lines in each panel show the initial profiles at the start of the calculation, while the colored lines show the profiles after $1.6\ \rm yr$ of evolution.
The dashed and solid lines in panel (c) denote heating and cooling, respectively.
The density profile for the low-resolution case is overplotted as a dark-blue dotted line.
{Alt text: Four color line graphs.}
}
\label{Fig_a2}
\end{figure}
\begin{figure}
\begin{center}
\includegraphics[trim=450 100 600 1300, scale = 0.13, clip]{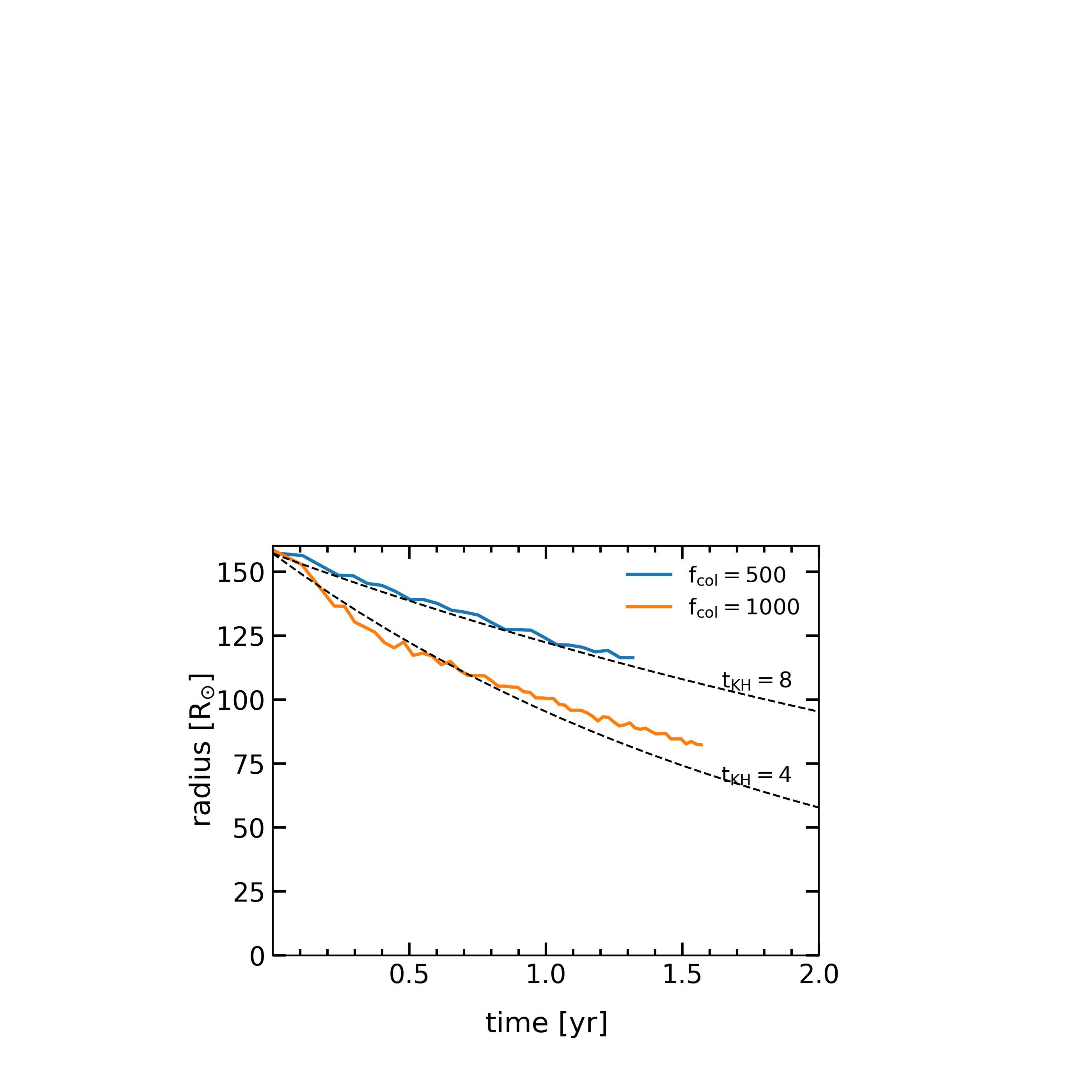}  
\end{center}
\caption{
Time evolution of the stellar radius after the onset of contraction for the cases with $f_{\rm col}=500$ (blue solid line) and $1000$ (orange solid line). The black dashed lines represent analytical solutions assuming constant KH timescale $t_{\rm KH}=8$ and $4\ \rm yr$ (equation~\ref{eq_Rstar}).
{Alt text: One line graph comparing simulations and analytic solutions.}
}
\label{Fig_a3}
\end{figure}
\section{Contraction of a Non-Rotating Star-Like Object}\label{app2}
We demonstrate contraction of a non-rotating hydrostatic gas sphere (star-like object) due to the energy-extraction methods introduced in section~\ref{sec2.2}. 
As an initial condition, we set up the same Lane-Emden sphere as in section~\ref{sec2.3}, but without rotation.

Fig.~\ref{Fig_a2} shows the enclosed-mass profiles of (a) the number density, (b) the internal luminosity $L\simeq 4\pi r^2F_{\rm trans}$, (c) the cooling/heating rates $q_{\rm trans}=\nabla \cdot \bm{F}_{\rm trans}$ and $q_{\rm rad}$ as defined in section~\ref{sec2.2}, and (d) the KH timescale $t_{\rm KH}\equiv |E_{\rm grav}|/L$, for the middle-resolution case with $f_{\rm col}=500$. The black lines in each panel represent the initial profiles at the start of the calculation, while the colored lines correspond to those after $1.6\ \rm yr$ of evolution. To examine resolution effects, we overplot the density profile for the low-resolution case in panel (a) as a dark-blue dotted line, demonstrating that the contraction behavior is insensitive to the resolution. 

For the initial temperature and density structure adopted here, the internal luminosity has a peak inside the star-like object (Fig.~\ref{Fig_a2}b, black line). As a result, the region interior to the luminosity peak undergoes cooling (Fig.~\ref{Fig_a2}c, black solid line), while the outer region is heated (Fig.~\ref{Fig_a2}c, black dashed line). Subsequently, the peak of the luminosity moves toward the stellar surface (Fig.~\ref{Fig_a2}b, blue line), resulting in the entire star-like object cooling (Fig.~\ref{Fig_a2}c, orange solid line). The energy transported from the interior is released near the stellar surface via $q_{\rm rad}$ (Fig.~\ref{Fig_a2}c, green line). As shown in Fig.~\ref{Fig_a2}(d), $t_{\rm KH}$ is almost uniform throughout the stellar interior, leading to homologous contraction.

Fig.~\ref{Fig_a3} shows the time evolution of the stellar radius after the onset of contraction for the cases with $f_{\rm col}=500$ (blue) and $1000$ (orange). A larger $f_{\rm col}$ leads to a higher luminosity, resulting in a shorter $t_{\rm KH}$ and hence a more rapid contraction. 
To examine whether the contraction proceeds as expected, we compare the simulation results with the analytic solution for a gas sphere of mass $M=10\ M_{\odot}$ and polytropic index $n=3/2$ that loses energy on a fixed KH timescale. In this case, the stellar radius evolves as
\begin{eqnarray}
\label{eq_Rstar}
R(t) \propto \exp \left(-\frac{3}{3-n}\frac{t}{t_{\rm KH}}\right).
\end{eqnarray}
The analytic solutions with $t_{\rm KH}=4$ and $8\ \rm yr$ are shown as dashed lines in Fig.~\ref{Fig_a3}, showing good agreement with the simulation results. Note that the increasing deviation at later times is mainly due to the increase in $t_{\rm KH}$ during the contraction.


\makeatletter
\renewenvironment{thebibliography}[1]
{%
  \par
  \vspace{2em}
  {\noindent\large\bfseries References\par}
  \vspace{1em}
  \list{\@biblabel{\@arabic\c@enumiv}}%
       {%
        \settowidth\labelwidth{\@biblabel{#1}}%
        \leftmargin\labelwidth
        \advance\leftmargin\labelsep
        \usecounter{enumiv}%
        \let\p@enumiv\@empty
        \renewcommand\theenumiv{\@arabic\c@enumiv}%
       }%
  \sloppy
  \clubpenalty4000
  \widowpenalty4000
  \sfcode`\.=\@m
}
{%
  \def\@noitemerr{\@latex@warning{Empty `thebibliography' environment}}%
  \endlist
}
\makeatother

\bibliography{hoge_fission}

\end{document}